# A high-speed lithium tantalate transmitter with non-volatile dispersion pre-compensation

Xinyang Yu[1,†], Miao Deng[1,†], Siyu Lu[1,†], Xinyu Hao[1], Yuhang Li[1], Siyu Chen[1], Mingming Zhang[1], Zhijin Zhao[1], Youmin Zhang[1], Kaifu Chen[1], Hao Zhang[1], Cheng Zeng[1,*], Siqi Yan[1,2,*], Jinsong Xia[1,*] and Ming Tang[1,2,*]

[1] School of Optical and Electronic Information and Wuhan National Laboratory for Optoelectronics, Huazhong University of Science and Technology, Wuhan 430074, China

[2] Hubei Optical Fundamental Research Centre, Wuhan 430074, China

*Email: zengchengwuli@hust.edu.cn; siqya@hust.edu.cn; jsxia@hust.edu.cn; tangming@hust.edu.cn

[†] These authors contributed equally to this work.

## Abstract

Non-volatile photonics enables optical circuits to retain programmed states without continuous power, advancing optical memristors, circuit trimming, and photonic computing. Yet its role in high-speed optical communications remains largely unexplored. Here, we demonstrate a monolithic lithium-tantalate-on-insulator transmitter that combines intrinsic ferroelectric memory with 110-GHz electro-optic modulation. Using an electrical pulse train, we program an input splitter to set the arm power imbalance of a Mach-Zehnder modulator, retaining this setting with zero holding power. During high-speed modulation, this passive imbalance imparts controllable pre-chirping to pre-compensate fiber dispersion and suppress power fading. Over 5 km of standard single-mode fiber, pre-chirping lowers the bit-error ratio (BER) of 56-GBaud four-level pulse-amplitude modulation (PAM4) by approximately 200-fold to $5.19 \times 10^{-4}$, below the hard-decision forward-error-correction (FEC) threshold. Reconfiguring the splitter further supports 64-GBaud PAM4 transmission at 128 Gbps below the soft-decision FEC threshold, and a single programmed state passively sustains FEC-compliant BERs at both symbol rates over 48 h. By offloading dispersion mitigation from power-hungry digital signal processing (DSP) into optical modulation while eliminating the static holding power of reconfigurable photonic tuning, this transmitter delivers a dual energy advantage for scalable optical interconnects.

## Introduction

Photonic integrated circuits (PICs) increasingly incorporate large arrays of tunable elements for applications ranging from optical interconnects for artificial intelligence systems to photonic computing, microwave photonics, and precision sensing.[1–5] Most programmable PICs use thermo-optic or electro-optic phase shifters to configure optical paths.[1,6,7] The induced phase shift relaxes when the heater current or bias voltage is removed.[1,7,8] In thermally tuned circuits with hundreds or thousands of elements, static tuning power can reach the watt scale, and heat from one element can shift the operating points of neighboring devices through thermal crosstalk.[6,9] Non-volatile integrated photonics addresses these constraints by separating the energy required to write an optical state from the power required to retain it.[10–13] Once programmed, a non-volatile element retains its state without a continuous electrical bias, eliminating static holding power and thermal crosstalk while preserving optical configurations across power interruptions and system perturbations.[12–15]

Non-volatile devices based on phase-change materials (PCMs), microelectromechanical systems (MEMS), and ferroelectric thin films have enabled photonic weight storage, programmable optical switching, post-fabrication trimming, and optical sensing.[11–13,16–18] In most demonstrations, the stored state defines a static or slowly varying circuit parameter.[11–13,17] For example, it selects an optical path, aligns a resonance, or sets a computational weight.[12,14,16] Using a stored state to shape the waveform of a high-speed transmitter places additional demands on the same optical path. Low propagation loss preserves the link power budget, multilevel non-volatile phase control provides a choice of waveform settings, and broadband electro-optic modulation supports high symbol rates.[19–22] Combining all three capabilities in a 110-GHz transmitter remains challenging.[10,13,18,23,24] PCM devices suffer from appreciable optical absorption and thermal switching crosstalk, while many latching MEMS devices provide only discrete stable positions.[10,17,23] Meanwhile, certain heterogeneous ferroelectric thin films offer intrinsic Pockels responses, yet propagation losses and high dielectric permittivities still impede microwave-optical velocity matching in broadband modulators.[13,18,24] How a retained optical state can shape a high-speed signal during modulation therefore remains largely unexplored.[13–15,18]

Congruent lithium-tantalate-on-insulator (LTOI) combines low-loss waveguides, defect-dipole-assisted ferroelectric domain switching, and broadband Pockels modulation in a single material platform.[25–28] Previous work has demonstrated non-volatile phase tuning and broadband electro-optic modulation on the same chip, with retained phase states used for circuit configuration and photonic computing.[28]

Here, we demonstrate a monolithic LTOI transmitter in which a retained ferroelectric state sets the pre-chirp of a high-speed optical signal to mitigate chromatic dispersion. Our transmitter integrates a ferroelectrically programmable input splitter with a 110-GHz traveling-wave Mach-Zehnder modulator (MZM), using the same lithium tantalate film for both functions. A write pulse train sets the optical power ratio between the MZM arms, and the splitter retains this ratio with zero static holding power after voltage removal. During high-speed modulation, this static imbalance dynamically generates a controlled transient pre-chirped waveform that suppresses dispersion-induced power fading. Over 5 km of standard single-mode fiber (SMF), tailored pre-chirping lowers the 56-GBaud PAM4 bit-error ratio (BER) by approximately 200-fold to $5.19 \times 10^{-4}$, well below the hard-decision forward-error-correction (HD-FEC) threshold. Reconfiguring the splitter to a dedicated state further supports 64-GBaud PAM4 transmission at 128 Gbps below the soft-decision FEC (SD-FEC) threshold. Following a single write operation and bias removal, the transmitter preserves its improved channel response and keeps pre-FEC BERs below the respective reference thresholds across all 16 sampling points over 48 h of observation at both symbol rates. As high-baud-rate direct-detection interconnects for artificial intelligence data centers face severe chromatic dispersion and escalating DSP power consumption, our monolithic architecture provides a doubly power-efficient solution. By offloading dispersion pre-compensation into optical modulation while eliminating the static holding power of reconfigurable photonic hardware, it addresses both electrical and optical power bottlenecks simultaneously.

# Results

## Monolithic LTOI transmitter with non-volatile pre-chirp control for dispersive links

Short-reach optical interconnects for artificial intelligence and data-center workloads rely on intensity-modulation and direct-detection (IM-DD) links for their low cost and transceiver simplicity.[19,29,30] Scaling IM-DD links to higher symbol rates, however, sharply narrows chromatic dispersion tolerance.[30–32] During fiber propagation, dispersion imparts frequency-dependent phase shifts that square-law photodetection converts into severe radiofrequency (RF) power fading and deep spectral nulls.[33,34] Electronic equalization near these nulls amplifies noise, and the high-speed processing required for compensation can increase receiver power consumption.[29,30,35] Optical-domain compensation acts on the optical field before photodetection.[32,35] Dispersive filters such as waveguide Bragg gratings and coupled microring resonators can counteract dispersion, but they introduce additional insertion loss, occupy chip area, and require spectral alignment.[36,37] Transmitter-side pre-chirping mitigates fading by controlling the transient optical phase within the intensity modulator itself.[38-41] Existing programmable pre-chirp transmitters use volatile tuners to maintain the selected chirp setting, adding static power consumption and heat dissipation across dense multi-channel arrays.[31] Here, we integrate a ferroelectrically programmable input splitter with a 110-GHz electro-optic modulator on a single congruent LTOI chip, as shown in Fig. 1a. Figure 1b to 1d illustrates how the stored splitter setting determines the chirp generated during high-speed push-pull modulation and how this chirp mitigates power fading after dispersive fiber transmission.

In Stage I of Fig. 1b, an electrical pulse train writes a persistent phase shift into the interferometric input splitter by exploiting the domain-dependent refractive index of lithium tantalate (LT).[28] In the defect-dipole model, lithium vacancies and tantalum antisite defects generate a built-in internal electric field. The programming pulse train reverses a controlled fraction of ferroelectric domains and alters the local effective electro-optic coefficient. Because defect reorientation is kinetically limited at room temperature, the built-in field retains its initial orientation.[26,27] Their Pockels interaction produces a persistent refractive-index perturbation $\Delta n_{e,k}$ and locks a non-volatile differential phase $\Delta \phi_k$ in state $k$, as derived in Supplementary Note 1. After the programming voltage is removed, interference in the front-end splitter passively maps $\Delta \phi_k$ onto a static optical power-splitting ratio between the two modulation arms. We define the normalized optical power fraction entering the first arm as $\gamma_k = P_{1,k} / (P_{1,k} + P_{2,k}) = \cos^2(\Delta \phi_k / 2)$, where $P_{1,k}$ and $P_{2,k}$ denote the optical powers entering arms 1 and 2. The intrinsic ferroelectric memory of LT thus retains the selected arm power ratio with zero static holding power and requires no additional memory material.

In Stage II of Fig. 1c, the asymmetrically weighted optical waves enter a traveling-wave MZM with an electro-optic bandwidth of 110 GHz. Separate electrodes allow the splitter to retain the programmed arm power ratio while the RF drive modulates the arm phases in symmetric push-pull operation via the reversible Pockels response of the same LT film. Crucially, the non-volatile state retains only the static interferometer imbalance, whereas the high-speed RF drive supplies the energy for data modulation and leaves the stored domain state undisturbed. Under symmetric push-pull driving, balanced arm powers produce chirp-free intensity modulation. By contrast, an asymmetric splitting ratio causes the combined optical phase to vary with the drive voltage and imparts a controllable transient frequency chirp.[31] Following the derivation in Supplementary Note 1, the small-signal chirp parameter $\alpha$ at quadrature with equal arm losses is given by

$$\alpha_{0,k} = \pm \frac{2\gamma_k - 1}{2\sqrt{\gamma_k(1-\gamma_k)}} \tag{1}$$

We select the chirp sign by exchanging the dominant arm power or biasing at the opposite quadrature slope. While stronger arm imbalance increases $\left|\alpha_{0,k}\right|$, it simultaneously lowers the ideal interferometric modulation contrast $V_k = 2\sqrt{\gamma_k(1-\gamma_k)}$ and the static extinction ratio $ER_k = (1+V_k)/(1-V_k)$. This coupling establishes a fundamental trade-off between pre-chirp strength and optical modulation amplitude.

In Stage III of Fig. 1d, interfering the unequally weighted fields generates a pre-chirped PAM4 signal that reshapes the dispersive fiber channel before square-law photodetection. Across an SMF of length $L$ and chromatic dispersion coefficient $D$, a modulation sideband at frequency $f$ accumulates a quadratic dispersive phase $\psi(f) = \pi\lambda_0^2 DLf^2/c$. Here $\lambda_0$ denotes the optical carrier wavelength and $c$ is the speed of light in vacuum. Under small-signal modulation, direct detection yields a normalized IM-DD channel response relative to the back-to-back baseline, given by $H_{IMDD}(f;k) = \sqrt{1+\alpha_{0,k}^2}\cos[\psi(f)+\arctan\alpha_{0,k}]$.[33,34] Programming a negative pre-chirp state with $\alpha_{0,k} < 0$ enhances the mid-band spectral response and pushes the first dispersion-induced power-fading null frequency $f_{0,k}$ upward according to

$$f_{0,k} = \sqrt{\frac{c}{2\lambda_0^2 DL}\left(1-\frac{2}{\pi}\arctan \alpha_{0,k}\right)} = f_{0,bal}\sqrt{1-\frac{2}{\pi}\arctan \alpha_{0,k}} \tag{2}$$

Here $f_{0,bal} = \sqrt{c/2\lambda_0^2 DL}$ denotes the first fading null of a balanced, chirp-free transmitter. According to Equation (2), negative pre-chirping extends the dispersion-limited channel bandwidth toward an asymptotic ceiling of $\sqrt{2}f_{0,bal}$ as $\alpha_{0,k}$ becomes increasingly negative. This analytical link translates a passively retained ferroelectric state into reconfigurable dispersion mitigation for high-speed optical interconnects.

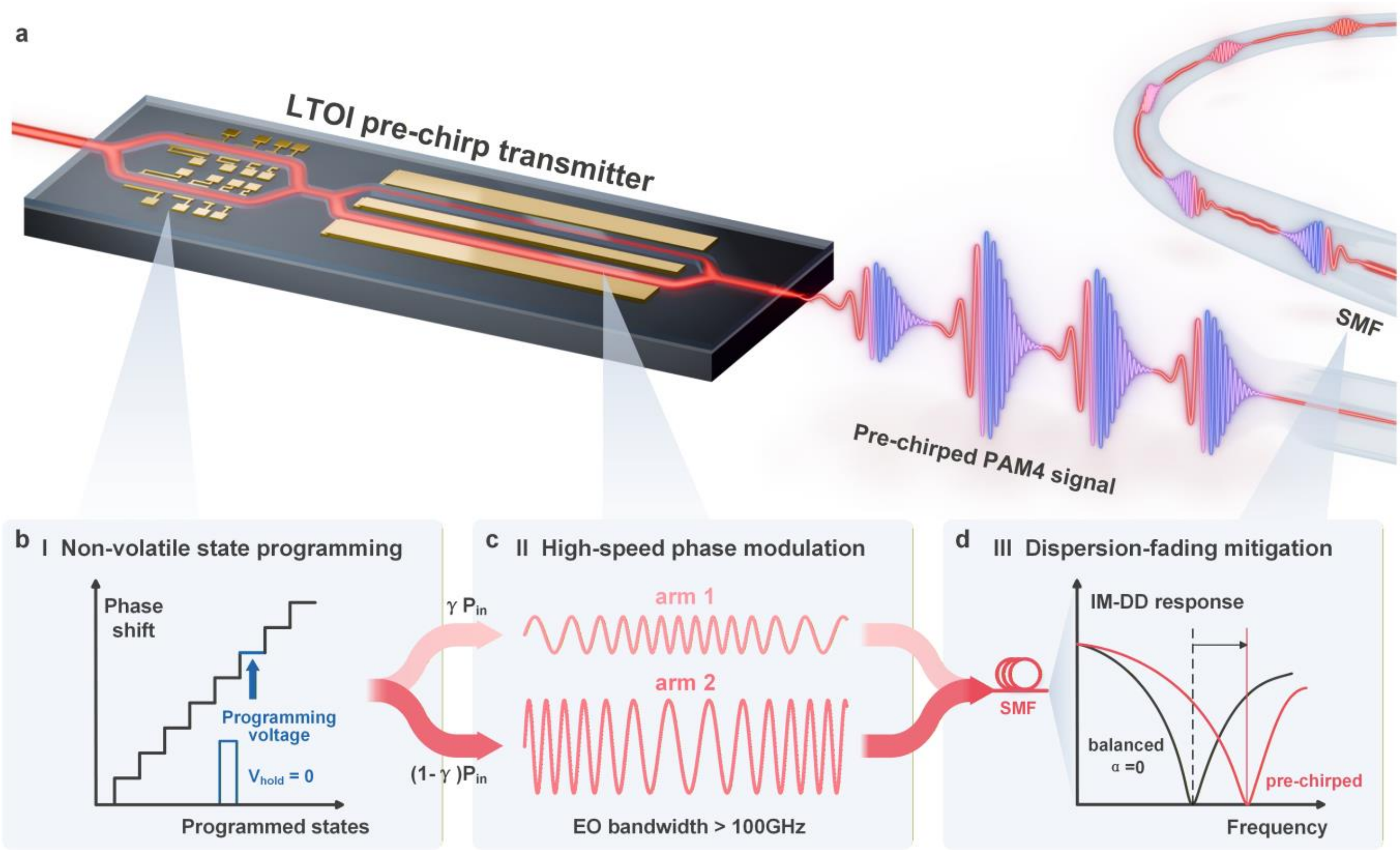

**Fig. 1 | Operating principle of the monolithic LTOI transmitter with non-volatile pre-chirp control.** a, A ferroelectrically programmable input splitter and a traveling-wave MZM integrated on a single LTOI chip for pre-chirped PAM4 transmission over SMF. b, Stage I illustrating discrete phase programming that sets the input splitting ratio, which is retained at zero holding voltage. c, Stage II illustrating high-speed push-pull phase modulation of the unequally weighted optical fields in the two MZM arms across an electro-optic bandwidth of 110 GHz. d, Stage III illustrating how negative transmitter chirp shifts the first power-fading null to a higher frequency following dispersive fiber propagation and direct detection.

## Broadband electro-optic modulation and non-volatile pre-chirp programming

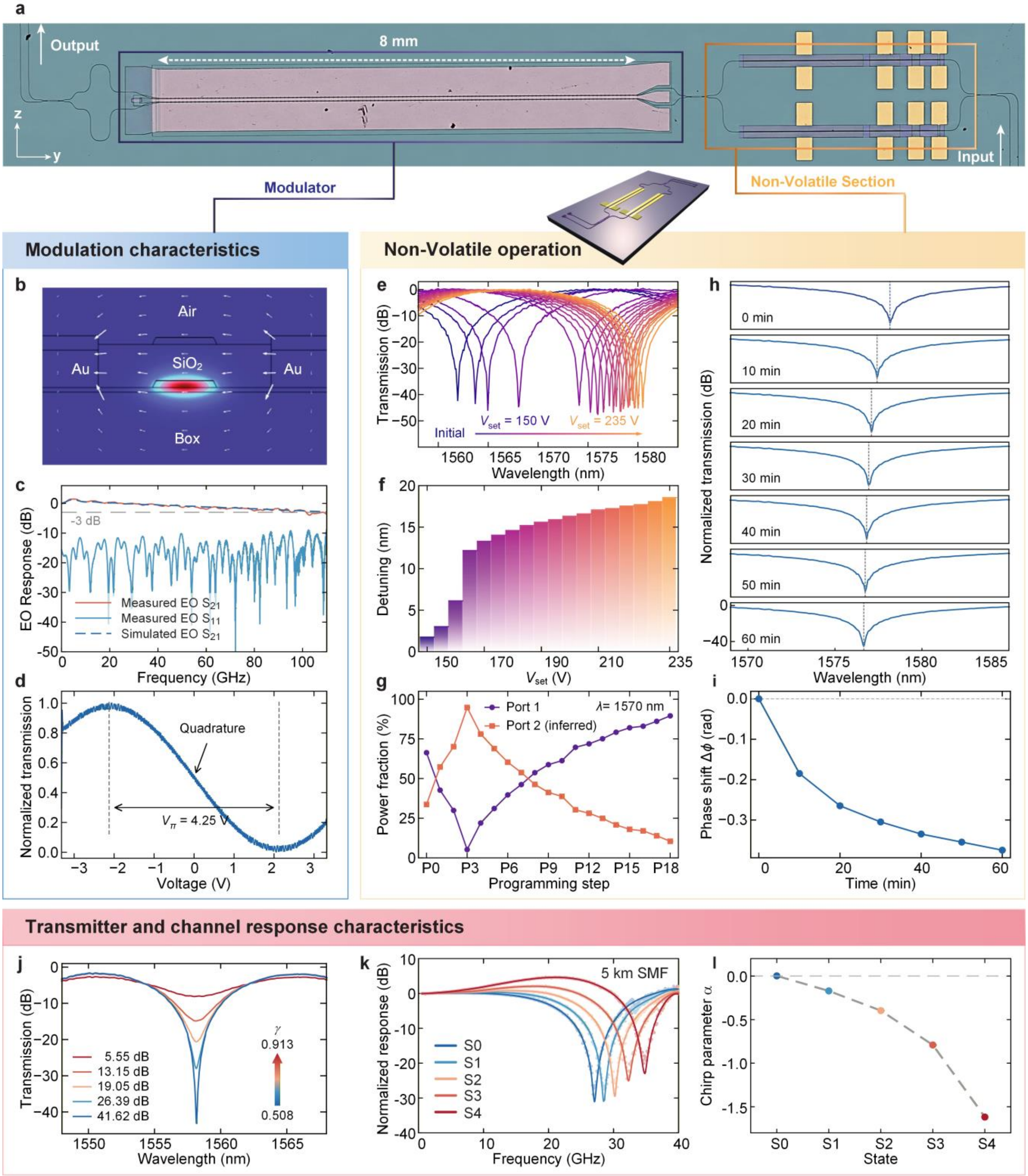

**Fig. 2 | Broadband electro-optic modulation and non-volatile pre-chirp programming of the LTOI transmitter.** a, Optical micrograph of the monolithic LTOI transmitter integrating an 8-mm-long traveling-wave MZM with a non-volatile interferometric input splitter containing four

programming electrode segments in a 64:16:4:1 length ratio over a 2-mm total length. b, Simulated optical-mode intensity distribution overlaid with microwave electric-field vectors across the modulation cross-section. c, Measured electro-optic $S_{21}$ and electrical $S_{11}$ alongside the simulated electro-optic $S_{21}$ up to the 110-GHz measurement limit, showing a fitted 3-dB bandwidth of 110 GHz. d, Measured normalized static transmission versus applied voltage, yielding a half-wave voltage $V_{\pi}$ of 4.25 V. e, Measured transmission spectra of a separate single-electrode AMZI with a 2-mm-long electrode and a 25-nm nominal FSR after sequential programming from 150 to 235 V in 5-V steps and subsequent voltage removal. f, Cumulative wavelength detuning versus programming voltage $V_{set}$ across steps P0 to P18. g, Normalized optical power fractions at 1570 nm across steps P0 to P18, with Port 1 extracted from the measured spectra and Port 2 inferred as its lossless complement. **h**, Short-term spectral evolution of the reinitialized AMZI over 60 min after programming at 200 V and removing the voltage, where 0 min denotes the first acquisition following initial rapid state relaxation and the vertical dashed lines mark the tracked dip wavelength at each time point. i, Equivalent phase shift $\Delta\varphi$ over 60 min calculated from the tracked spectral minimum using an initial local FSR of 25.16 nm. j, Measured output spectra of the complete transmitter across five programmed states showing static extinction ratios from 41.62 to 5.55 dB, with the color bar indicating the inferred effective arm power fraction $\gamma$ from 0.508 to 0.913. k, Measured (dots) and fitted (curves) normalized electrical power-fading responses of the complete transmitter over 5 km of SMF for states S0 to S4 at 1549.5 nm, referenced to the back-to-back baseline using a 0.5 to 40 GHz periodic Gaussian noise probe. l, Dynamic effective chirp parameter $\alpha$ for states S0 to S4 inverted from the median fitted first fading-null frequencies in k.

To pair broadband modulation with zero-holding-power chirp control on a single chip, we monolithically integrated a front-end non-volatile interferometric splitter with an 8-mm-long traveling-wave MZM, as shown in Fig. 2a. Four independently addressable programming electrode segments follow a 64:16:4:1 length ratio across a 2-mm total interaction length, enabling both coarse and fine power-splitting adjustments while physically isolating the programming electrodes from the high-speed RF electrodes. In Fig. 2b, the simulated modulation cross-section shows tight overlap between the microwave electric field and the optical mode, which exhibits a group index of approximately 2.2.

We measured the small-signal electro-optic response up to the 110-GHz instrumental limit in Fig. 2c, where the flat electro-optic $S_{21}$ closely tracks our simulation alongside low electrical reflection $S_{11}$ and yields a fitted 3-dB bandwidth of 110 GHz. From the static transfer characteristic in Fig. 2d, we extracted a half-wave voltage $V_\pi$ of 4.25 V, corresponding to a voltage-length product $V_\pi L$ of 3.40 V • cm. Together, these measurements confirm a 110-GHz modulation baseline that supports high-baud-rate transmission without electro-optic bandwidth bottlenecks.

We isolated and quantified the intrinsic non-volatile phase-tuning range using a separate asymmetric Mach-Zehnder interferometer (AMZI) with a single 2-mm-long electrode, a 6-μm gap, and a 25-nm nominal free spectral range (FSR). Starting from the initial state, we used the pulse protocol detailed in Methods to step the programming voltage from 150 to 235 V in 5-V increments without intervening resets and recorded each spectrum after removing the voltage. Figure 2e and Fig. 2f show that the interference minimum shifts progressively toward longer wavelengths across programming steps P0 to P18, reaching a cumulative detuning of approximately 18.6 nm. Using the local spectral periodicity, this displacement corresponds to a retained phase shift of approximately $1.45\pi$, which comfortably exceeds the $\pi$ range needed for complete splitting reconfiguration. Smaller wavelength increments at higher voltages reflect progressive saturation of the cumulative ferroelectric switching response. In Fig. 2g, we evaluated the normalized power fractions at 1570 nm across P0 to P18 by inferring Port 2 as the lossless complement of Port 1. The power distribution spans strongly imbalanced states and crosses a near-balanced condition, confirming wide-range optical weighting on the LTOI platform.

To characterize post-write relaxation dynamics, we reinitialized the single-electrode AMZI, programmed it at 200 V, and monitored its spectrum for 60 min after removing the bias. Defining 0 min at the first acquisition following initial rapid state relaxation, Fig. 2h tracks the interference minimum from 1578.16 to 1576.66 nm over the subsequent 60 min. Based on the initial local FSR of 25.16 nm, this spectral drift corresponds to an equivalent phase shift of approximately −0.375 rad in Fig. 2i. Crucially, most of the remaining depolarization drift occurs within the first 20 to 30 min, after which the drift slope flattens noticeably. The relaxation measured in this single-electrode AMZI provides a reference for the post-programming evolution of the optical state. The segmented splitter in the complete transmitter has a different programming history and spatial distribution of the programmed phase, which may lead to a different relaxation response.

While calibration steps P0 to P18 establish the full phase-tuning capacity of the single-electrode AMZI, practical pre-chirping requires precise optical imbalance control on the complete transmitter. Using the four-segment weighted splitter on a complete transmitter chip, we programmed five discrete static states and measured their transmission spectra around the interference minimum near 1558 nm in Fig. 2j. Across these states, the static extinction ratio tunes monotonically from 41.62 down to 5.55 dB. Under symmetric output recombination and negligible differential arm loss, this extinction-ratio range corresponds to an effective arm power fraction $\gamma$ spanning from 0.508 to 0.913, as detailed in Methods. These measurements confirm deterministic, non-volatile control over on-chip arm weighting, while showing that deep imbalance lowers the static extinction ratio toward 5 dB.

To directly verify dispersive channel reshaping, we programmed a separate, nominally identical transmitter chip into five operating states S0 to S4 and measured their small-signal frequency responses after 5 km of SMF. Whereas the static extinction ratio in Fig. 2j is resolved at the interference minimum near 1558 nm, we operated this transmission chip at 1549.5 nm directly at its 3-dB quadrature point without a DC bias. We probed the link with a 0.5 to 40 GHz periodic Gaussian noise signal, referenced each 5-km response to the back-to-back baseline, and took the pointwise median of full-band fits across repeated runs, as detailed in Supplementary Note 2 and Supplementary Fig. 2. In Fig. 2k, stronger negative pre-chirping lifts the mid-band response and shifts the first power-fading null monotonically from 27.08 GHz in S0 to 34.79 GHz in S4, achieving a 1.28-fold bandwidth expansion. Inverting these median fitted null frequencies via Equation (2) yields the dynamic effective chirp parameters in Fig. 2l, which progress monotonically from +0.002 in S0 to −1.62 in S4. We also verified a deeper pre-chirp state S5 in Supplementary Fig. 2 that pushes the first fading null to 36.48 GHz, providing a 1.35-fold expansion for subsequent 64-GBaud operation.

## Reconfigurable pre-chirping for high-speed PAM4 transmission

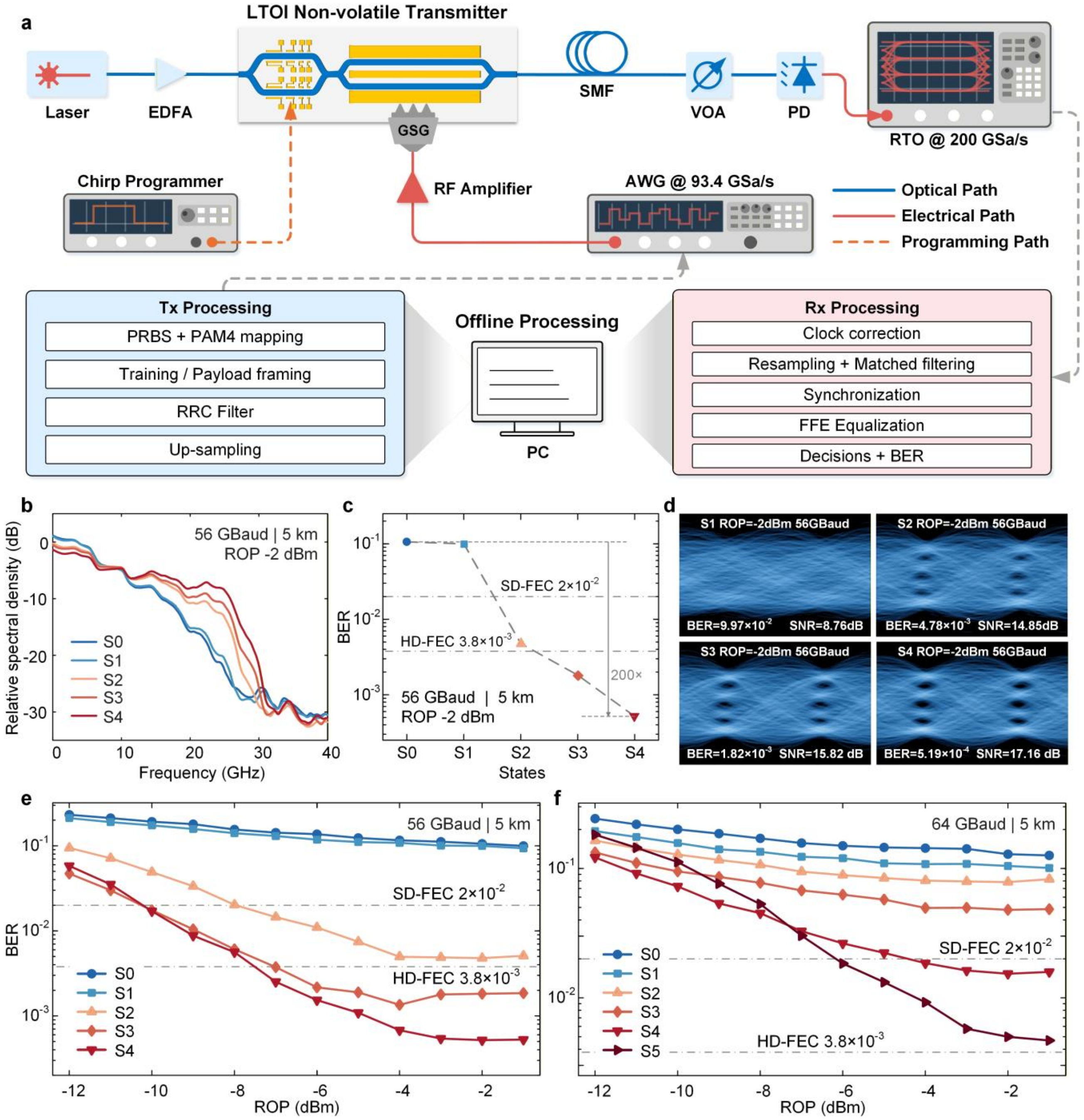

**Fig. 3 | Enhanced PAM4 transmission through reconfigurable non-volatile pre-chirping.** a, Experimental setup and offline digital signal processing workflow for high-speed PAM4 transmission using the non-volatile LTOI transmitter. b, Relative received electrical power spectra for states S0 to S4 at 56 GBaud and an ROP of −2 dBm, extracted before equalization. c, Measured pre-FEC BER across states S0 to S4 for 56-GBaud PAM4 transmission over 5 km of SMF at −2 dBm ROP. d, Post-

equalization 56-GBaud PAM4 eye diagrams for states S1 to S4 at $-2$ dBm ROP with annotated BERs and effective SNRs. e, f, Measured pre-FEC BER versus ROP over 5 km of SMF across programmed states for 56-GBaud PAM4 in e and 64-GBaud PAM4 in f, where state S5 is programmed specifically for 64-GBaud operation.

To verify whether these reshaped dispersive channel responses translate into tangible transmission gains, we evaluated high-speed IM-DD PAM4 links using the experimental setup and offline DSP workflow shown in Fig. 3a. We amplified continuous-wave light at 1549.5 nm using an erbium-doped fiber amplifier and coupled it into the LTOI transmitter, where the pre-programmed input splitter locked a static power imbalance between the two modulation arms. On the transmitter side, we mapped a pseudorandom bit sequence into PAM4 symbols, structured the data into training and payload frames, applied root-raised-cosine pulse shaping, and upsampled the waveform for playback on a 93.4-GSa/s arbitrary waveform generator. After electrical amplification, this high-speed RF waveform drove the traveling-wave MZM via a ground-signal-ground probe, dynamically generating a pre-chirped optical PAM4 signal. The modulated signal propagated through 5 km of SMF before passing through a variable optical attenuator that controlled the received optical power (ROP) ahead of photodetection. We digitized the detected electrical waveform using a 200-GSa/s real-time oscilloscope and performed offline clock correction, resampling, matched filtering, synchronization, linear equalization, and BER calculation. Crucially, we used the same 21-tap linear feed-forward equalizer architecture for all programmed states, allowing us to compare their transmission performance at fixed receiver equalizer complexity.

At 56 GBaud and a fixed ROP of $-2$ dBm, programmable non-volatile pre-chirping transformed a severely faded dispersive channel into a clean, high-margin transmission link. Figure 3b compares the received electrical spectra across five programmed states from S0 to S4, extracted prior to receiver matched filtering and equalization. In the baseline state S0 and weakly chirped state S1, chromatic dispersion heavily eroded the mid-to-high frequency components of the received signal. From S2 to S4, the received electrical spectra showed progressively less attenuation at high frequencies, consistent with the shift of the first fading null to higher frequencies in the small-signal measurements. At $-2$ dBm ROP in Fig. 3c, the pre-FEC BER decreased by a factor of approximately 200, from $1.06 \times 10^{-1}$ in S0 to $5.19\times10^{-4}$ in S4, pushing both S3 and S4 below the HD-FEC threshold of $3.8\times10^{-3}$.[31,40] The equalized eye diagrams in Fig. 3d resolve this signal recovery across states S1 to S4. In S1, the equalized PAM4 eyes were nearly closed, with a measured BER of $9.97\times10^{-2}$ and an effective signal-to-noise ratio (SNR) of 8.76 dB. Switching to state S2 opened the eye structure markedly, boosting the effective SNR by 6.09 dB to 14.85 dB and cutting the BER to $4.78\times10^{-3}$ below the SD-FEC limit. Programming states S3 and S4 sharpened all four amplitude levels even further, improving the BER to $1.82\times10^{-3}$ with 15.82 dB SNR in S3 and finally reaching $5.19\times10^{-4}$ with 17.16 dB SNR in S4. Overall, tailored pre-chirping delivered an 8.4 dB effective SNR gain over state S1.

We next measured the 56-GBaud pre-FEC BER over 5 km of SMF while varying the ROP from −12 to −1 dBm in 1-dB steps, which is shown in Fig. 3e. States S0 and S1 remained above the SD-FEC threshold of $2\times10^{-2}$ throughout the sweep, consistent with the strong in-band fading observed in these states. State S2 reached the SD-FEC threshold at −7 dBm, yet its BER leveled off near $5\times10^{-3}$ at higher ROPs. States S3 and S4 reached the SD-FEC threshold at −10 dBm, representing a 3-dB sensitivity improvement over S2, and both fell below the HD-FEC threshold at −7 dBm. Notably, S3 and S4 closely overlapped in the noise-limited low-power regime from −12 to −9 dBm, whereas they diverged clearly at higher received powers as dispersion penalties took over. In this dispersion-limited regime above −7 dBm, state S4 pulled steadily below S3 and kept the measured BER well below the HD-FEC limit at every power point from −7 to −1 dBm. Tailored pre-chirping thus lowers receiver power requirements while eradicating the high-power dispersion floor.

We then increased the symbol rate to 64 GBaud at 128 Gbps over the same 5-km span in Fig. 3f. At this higher symbol rate, the PAM4 spectrum extended further into the frequency range affected by dispersion-induced fading shown in Fig. 2k, increasing the transmission penalty for the same pre-chirp setting. States S0 to S3 stayed above the SD-FEC threshold across the entire −12 to −1 dBm power sweep. Even state S4, which comfortably cleared HD-FEC at 56 GBaud, struggled under this steeper dispersion burden. It crossed below the SD-FEC limit only at −4 dBm and stalled at a BER of $1.59\times10^{-2}$ at −1 dBm. To restore link margin at 128 Gbps, we reconfigured the input splitter to a dedicated pre-chirp state S5 tailored specifically for 64-GBaud operation. Figure 3f reveals an instructive physical crossover between states S4 and S5 across optical power. At low received powers below −8 dBm, state S5 exhibited slightly higher BERs than S4 because its stronger arm power imbalance reduced the optical modulation contrast in the noise-limited regime. Once the ROP rose above −7 dBm into the dispersion-limited regime, enhanced fading suppression outweighed this contrast penalty and S5 overtook S4 decisively. Selecting state S5 reclaimed 2 dB of receiver sensitivity by lowering SD-FEC compliance from −4 to −6 dBm, and it drove the BER down to $4.68 \times 10^{-3}$ at −1 dBm to closely approach the HD-FEC threshold. Taken together, the 56-GBaud and 64-GBaud demonstrations confirm that programmable pre-chirping can be actively matched to the target symbol rate to maximize transmission margin over dispersive fiber links.

## Dispersion-mitigated transmission without static holding power

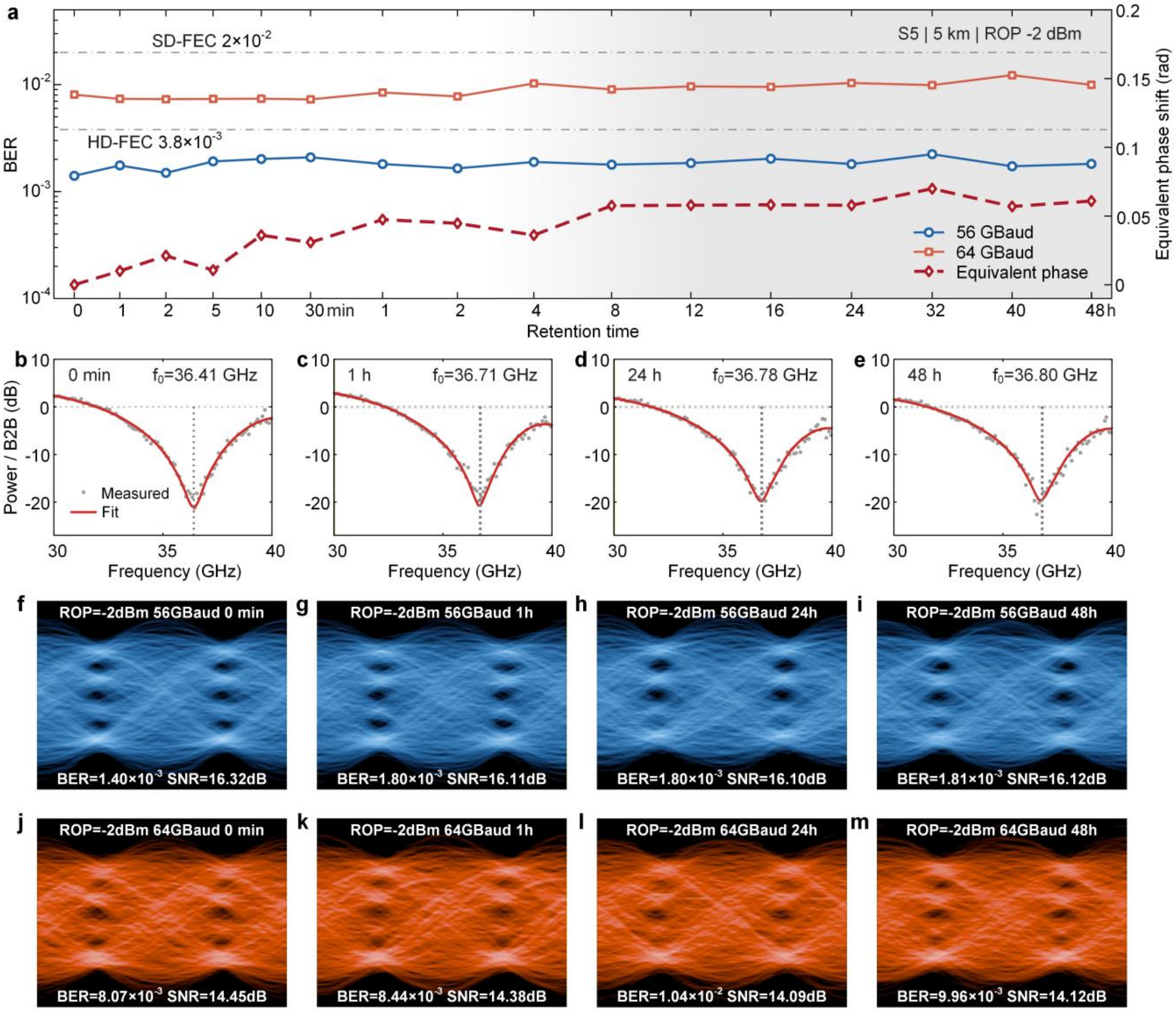

**Fig. 4 | Non-volatile retention of the programmed pre-chirp state and PAM4 transmission stability.** a, Measured pre-FEC BERs for 56-GBaud and 64-GBaud PAM4 transmission over 5 km of SMF at −2 dBm ROP on the left axis, plotted alongside the model-extracted equivalent phase shift on the right axis. The horizontal time axis transitions from minutes to hours. Time zero marks the first sampling point after an initial 20-min post-write settling and link-verification interval. b to e, Electrical power-fading responses at 0 min (b), 1 h (c), 24 h (d) and 48 h (e), each normalized to the back-to-back baseline. Gray dots show the measured data, red curves show the model fits, and vertical dotted lines mark the fitted first fading-null frequencies $f_0$. f to i, Post-equalization 56-GBaud PAM4 eye diagrams at 0 min in f, 1 h in g, 24 h in h, and 48 h in i with annotated BERs and effective SNRs. j to

m, Corresponding post-equalization 64-GBaud PAM4 eye diagrams at 0 min in j, 1 h in k, 24 h in l, and 48 h in m.

We assessed retention of the programmed pre-chirp setting over 48 h by measuring the electrical frequency response and PAM4 transmission over 5 km of SMF at an ROP of −2 dBm in Fig. 4. We programmed the input splitter once to state S5, selected for 64-GBaud operation, and disconnected the programming bias. According to the relaxation measurements in Fig. 2h and Fig. 2i, we allowed the fast initial transient to subside for 20 min during link verification before defining 0 min as the start of our 48-h observation period. Throughout the 48-h test, the splitter retained its setting without a holding voltage, further programming pulses, or feedback control, while the RF drive supplied the energy for data modulation. At 16 discrete time points, we measured the link frequency response and the pre-FEC BER at both 56 and 64 GBaud using the same S5 setting.

At the device level, we tracked physical retention kinetics by recording the normalized electrical power-fading response referenced to the back-to-back baseline across the 48-h window. Representative transfer curves at 0 min, 1 h, 24 h, and 48 h appear in Fig. 4b to 4e. Over two full days without any holding voltage, the fitted power-fading null frequency $f_0$ barely moved. Starting at 36.41 GHz at 0 min, $f_0$ shifted slightly to 36.71 GHz after 1 h and then settled nearly stationary at 36.78 GHz at 24 h and 36.80 GHz at 48 h. Notably, 0.30 GHz of the 0.39 GHz total shift occurred within the very first hour, leaving less than 0.10 GHz of residual spectral drift across the remaining 47 h. Mapping these measured fading nulls through our dispersive channel model yielded the equivalent phase trajectory of the non-volatile splitter arm on the right axis of Fig. 4a. Consistent with the spectral kinetics, physical relaxation occurred predominantly within an initial 8-h window before flattening into a stable plateau. Across the entire 48-h test window, the model-extracted equivalent phase stayed tightly bounded, showing a maximum excursion of approximately 0.070 rad and a net shift of only 0.061 rad relative to the first measured baseline at 0 min. Note that the phase shifts in Fig. 2i and Fig. 4a are referenced to different starting points and rely on different readout methods. We extracted the AMZI drift directly from optical spectral shifts, whereas we inferred the transmitter phase change from the dispersive channel response starting approximately 20 min after voltage removal. Together with their distinct programming histories and electrode geometries, these methodological differences preclude a direct quantitative comparison between the two drift values. Within the 48-h link observation window, however, these channel measurements confirm that the programmed ferroelectric state preserves its reshaped frequency response with minimal drift.

At the system level, this bounded physical relaxation left high-speed PAM4 transmission virtually unscathed, as shown by the time-resolved BER trajectories on the left axis of Fig. 4a. Both symbol rates showed only a modest initial uptick during the first 4 h before settling into a remarkably flat regime over the remaining 44 h. Across all 16 measurements, 56-GBaud operation stayed well below the HD-FEC threshold with BERs ranging narrowly from $1.40 \times 10^{-3}$ to $2.15 \times 10^{-3}$. At 64 GBaud, every measurement likewise stayed below the SD-FEC threshold within a tight band from $7.28 \times 10^{-3}$ to $1.22 \times 10^{-2}$. We provide direct time-domain verification through post-equalization eye diagrams at 0 min, 1 h, 24 h, and 48 h in Fig. 4f to 4i for 56 GBaud and Fig. 4j to 4m for 64 GBaud. Across two full days of unpowered retention, neither symbol rate showed noticeable eye closure or level compression. Quantitatively, the annotated effective SNR stayed locked within a 0.22-dB span from 16.10 to 16.32 dB at 56 GBaud and within a 0.36-dB span from 14.09 to 14.45 dB at 64 GBaud. Taken together, these combined channel and link measurements demonstrate that a single write operation keeps pre-FEC BERs for both 56-GBaud and 64-GBaud PAM4 below their respective HD-FEC and SD-FEC reference thresholds across all 16 sampling points over 48 h of observation without static holding power or active feedback control for chirp retention.

## Discussion

This work shows that a passively retained ferroelectric state can set the transient chirp generated during high-speed electro-optic modulation and thereby mitigate dispersion-induced fading in a fiber link. The monolithic LTOI transmitter combines low-loss waveguides, 110-GHz Pockels modulation, and intrinsic multilevel non-volatile phase control in the same material. Combining these properties presents distinct challenges across non-volatile platforms.[10,13,18,23,24] Phase-change materials offer large refractive-index contrasts, although optical absorption and thermal crosstalk during switching can limit device performance.[10,42,43] In latching microelectromechanical devices, suspended structures complicate packaging, many designs provide only discrete stable states, and broadband data modulation requires a separate mechanism.[17,23] In heterogeneous ferroelectric platforms such as barium titanate and lead zirconate titanate, waveguide propagation loss can constrain the optical power budget, while large, frequency-dependent dielectric permittivities can increase microwave loading and complicate impedance and velocity matching.[13,18,24] By contrast, monolithic congruent LTOI pairs defect-dipole-assisted ferroelectric-domain switching with the reversible Pockels effect inside a single low-loss waveguide material without added absorptive media.[25–28] This intrinsic material synergy advances LTOI non-volatile photonics beyond earlier demonstrations of static circuit configuration and photonic computing into dynamic, transmission-level optical signal conditioning.[28]

At the system level, the core advantage of this architecture stems from a fundamental timescale separation in optical interconnects. Whereas data modulation operates at tens to hundreds of gigabaud, the accumulated chromatic dispersion of a deployed fiber link remains quasi-static. A write-once, passively retained input splitter directly matches this regime by decoupling intermittent state programming from continuous Pockels modulation. High-speed RF drive power remains necessary for data encoding, while maintaining the static pre-chirp interferometer configuration consumes zero static holding power. In dense wavelength-division-multiplexed (WDM) transmitter arrays,[44,45] passive retention could reduce the heat load and thermal crosstalk associated with continuously heated chirp tuners and simplify the circuitry needed to maintain each setting. In our single-transmitter experiment in Fig. 4, the equivalent splitter phase inferred from the fitted fading-null frequency showed a net shift of 0.061 rad relative to the start of the 48-h observation period. With S5 programmed once, all 16 BER measurements remained below the HD-FEC threshold at 56 GBaud and the SD-FEC threshold at 64 GBaud, without reprogramming or feedback control of the splitter.

Examining dispersion mitigation across the electrical and optical domains clarifies the physical value of pre-chirping. In double-sideband IM-DD links, chromatic dispersion changes the relative phases of the carrier and modulation sidebands, and destructive interference between the carrier-sideband beat terms at the photodetector produces frequency-dependent RF power fading.[33,34] Linear equalization enhances noise near a deep fade, and a spectral null precludes exact linear inversion.[29,30] Nonlinear approaches, including Volterra filters and neural-network equalizers, can mitigate some transmission impairments at the cost of additional computation, power consumption, and latency.[29,30,35,40] Optical pre-chirping acts before photodetection, modifying the detected link response by shifting the first fading null to a higher frequency.[31,33,34] In our experiments, the BER improved with the same 21-tap feed-forward equalizer architecture across programmed states. Table 1 situates our monolithic transmitter within the broader landscape of integrated optical dispersion mitigation. Dedicated external networks, including programmable MZI lattice filters, tunable chirped waveguide Bragg gratings (CWBG), cascaded microring arrays (MRR), and optical signal processors (OSP), compensate wider dispersion ranges, yet placing them alongside a modulator adds optical stages, substantial insertion loss, and volatile tuning overhead.[35–37,46] By embedding non-volatile chirp control directly inside a 110-GHz MZM, our platform uniquely unites in-situ hardware simplicity, reconfigurability, and zero static holding power for pre-chirp state retention.

Equations (1) and (2) identify a trade-off between fading suppression and modulation contrast in the push-pull MZM. In the small-signal dispersive model, increasing the magnitude of negative chirp shifts the first fading null toward an asymptotic limit of $\sqrt{2}$ times its chirp-free frequency, a maximum increase of 41.4% in the first-null frequency. Experimentally, the null shifted from 27.08 GHz in the nearly chirp-free state S0 to 36.48 GHz in S5, a factor of 1.35. As the arm power imbalance increases, the incremental shift in null frequency diminishes, while the static extinction ratio and optical modulation amplitude decrease. This trade-off is evident at 64 GBaud: S5 gave a slightly higher BER than S4 at low received powers but a lower BER at higher powers, where stronger fading suppression outweighed the loss of modulation contrast. Among the states evaluated at each symbol rate, S4 gave the lowest BER at higher received powers at 56 GBaud, and S5 did so at 64 GBaud (Fig. 3). The sensitivity of the 64-GBaud BER to the programmed chirp indicates that dispersion-induced fading was a significant limitation over the 5-km C-band link.

This distinction indicates that operating over channels with lower accumulated dispersion can unlock the full broadband potential of our 110-GHz LTOI transmitter. In the second-order dispersive regime of Equation (2), the first power-fading null follows the scaling relation $f_0 \propto (|D|L)^{-1/2}$. Lowering the accumulated dispersion therefore pushes the fading boundary rapidly toward higher frequencies. For optical interconnects advancing beyond 100 GBaud, such conditions arise naturally in shorter C-band spans and O-band WDM channels, where residual edge-wavelength dispersion still imposes quadratic symbol-rate penalties.[30,31,47] Emerging antiresonant hollow-core fibers provide a concrete quantitative benchmark for this frequency extension.[48] At 1550 nm, replacing SMF with nested antiresonant nodeless fiber lowers the dispersion coefficient D from 17 to approximately 2.1 $ps \cdot nm^{-1} \cdot km^{-1}$ and expands the null frequency by a factor of 2.85. At the same 5-km reach and programmed chirp state, the first fading null shifts from approximately 36.5 to 104 GHz and aligns closely with the 110-GHz modulator bandwidth. Across both mainstream O-band networks and emerging low-dispersion fibers, non-volatile pre-chirping thus offers a lightweight, zero-holding-power degree of freedom to broaden link margins at ultra-high symbol rates.

Realizing the full system-level promise of non-volatile LTOI transmitters motivates continued material, device, and circuit engineering. Although pre-chirp state retention consumes zero static holding power, lowering the ferroelectric switching voltage and quantifying the single-write energy remain essential steps toward practical transceiver integration. Material doping may lower the coercive field, and transparent conductive oxide electrodes could enable narrower electrode gaps and lower programming voltages.[49,50] Tailored programming pulse waveforms and interface engineering may further suppress depolarization and charge relaxation during the initial hours after writing.[27,28] Curbing this early relaxation will tighten phase stability across operating windows extending well beyond the 48-h benchmark in Fig. 4. At the circuit level, we can monolithically co-integrate the non-volatile pre-chirp splitter with non-volatile bias control on the same LTOI chip.[28] Such co-integration removes external DC bias sources and thermo-optic heaters simultaneously, pointing toward all-passive-bias WDM transmitter arrays.

In summary, we have demonstrated that a passively retained ferroelectric state in lithium tantalate can control the transient chirp of a high-speed optical signal. Our monolithic transmitter integrates a non-volatile input splitter with a 110-GHz electro-optic modulator, allowing the pre-chirp setting to be programmed for a dispersive link and retained with zero static holding power. Over 5 km of SMF, pre-chirping reduced the 56-GBaud PAM4 BER by approximately 200-fold to $5.19 \times 10^{-4}$, while reconfiguring the splitter enabled 64-GBaud transmission below the SD-FEC threshold. Across 48 h of observation, a single programmed state kept pre-FEC BERs below the HD-FEC and SD-FEC thresholds at 56 and 64 GBaud, respectively. By linking a persistent ferroelectric state to optical phase control at the symbol timescale, this architecture addresses a central power bottleneck in high-baud-rate IM-DD interconnects for artificial intelligence data centers. It relieves dispersion-driven electronic DSP overhead through optical-domain pre-compensation while eliminating the static holding power of reconfigurable photonic tuning, establishing a doubly power-efficient paradigm for scalable optical communications.

**Table 1 | Comparison of integrated optical dispersion mitigation in IM-DD links.**

| Ref and approach | Single-lane configuration | $f_N/f_{0,bal}$ [a] | Tuning complexity N [b] | Holding power (mW) [c] | Extra loss (dB) |
| --- | --- | --- | --- | --- | --- |
| 46<br>Lattice Filter | PAM4 26.56 GBaud<br>C-band 40km HD-FEC | 1.44 | 1 | 470 | 20 |
| 36<br>CWBG | PAM4 107 GBaud<br>C-band 30km HD-FEC | 4.83 | Not tunable | N.A. | 6 |
| | PAM8 104 GBaud<br>C-band 30km SD-FEC | 4.69 | | | |
| 37<br>Cascaded MRR | PAM4 32 GBaud<br>C-band 40km HD-FEC | 1.73 | 16 | ≈140 | 14.8 |
| 35<br>OSP | PAM4 100 GBaud<br>C-band 5km HD-FEC | 1.85 | 28 | 108 | ≈15 |
| 31<br>Pre-chirping | PAM4 100 GBaud<br>O-band 10km HD-FEC | 1.04 | 1 | 1.98 | ≈1 |
| This work<br>Non-volatile Pre-chirping | PAM4 56 GBaud<br>C-band 5km HD-FEC | 1.03 | 1 | 0 | ≈1 |
| | PAM4 64 GBaud<br>C-band 5km SD-FEC | 1.18 | | | |

[a] $f_N/f_{0,bal}$ is the ratio of the single-lane Nyquist frequency to the first power-fading null of the uncompensated bare fiber under zero-chirp balanced modulation. Definitions, nominal dispersion values and calculation details are provided in **Supplementary Note 3**.

[b] N counts dispersion-tuning controls only, covering a shared bias channel for the lattice filter, microheaters for the MRR and OSP chips, or a single splitter control for pre-chirping.

[c] Static holding power covers dispersion-tuning actuators only. For this work, zero holding power applies specifically to pre-chirp state retention.

# Methods

## Device fabrication

Fabrication began with a NanoLN wafer consisting of a 400-nm-thick x-cut LTOI film on a 4.7-μm-thick buried oxide layer. The waveguide patterns were defined by electron-beam lithography (EBL) and transferred into the LTOI film by inductively coupled plasma (ICP) dry etching with $Ar^+$ ions. The etch depth was 240 nm, and the resulting waveguide sidewall angle was 70°. The gold electrodes were subsequently formed by photolithography, gold evaporation, and lift-off.

## Non-volatile programming and characterization

We characterized non-volatile phase programming on a separate single-electrode AMZI with a 2-mm-long electrode, a 6-μm gap, and a 25-nm nominal FSR. Electrical pulses generated by a RIGOL Technologies DG4062 signal generator were amplified using an Aigtek ATA-2081 high-voltage amplifier and applied to the device through a DC probe, and the device’s transmission spectra were measured using a Santec TSL-550 tunable laser and a Santec MPM-210 multiport optical power meter. Across programming steps P0 to P18 in Fig. 2e and Fig. 2f, we increased the voltage sequentially from 150 to 235 V in 5-V increments without intervening resets. At each voltage, we applied 15 square-wave cycles with a 2-s period and a 50% duty cycle, alternating between 0 V and the target voltage for 1 s per level. After removing the voltage, we waited for the initial rapid state relaxation to subside before acquiring each spectrum. For the 60-min relaxation measurement in Fig. 2h and Fig. 2i, we programmed the AMZI at 200 V using the same square-wave pulse train, removed the voltage, and began the 60-min acquisition once the initial rapid state relaxation had subsided. For the static output spectra of the complete transmitter in Fig. 2j, we inferred the effective arm power fraction $\gamma$ from the measured static extinction ratio ER assuming symmetric recombination and negligible differential arm loss. Using the linear maximum-to-minimum transmission ratio $R = 10^{ER/10}$, we calculated $\gamma$ from the relation $\gamma = 1/2 \pm \sqrt{R}/(R+1)$.

## Dispersive channel response and dynamic chirp extraction

We characterized the dispersive link frequency responses in Fig. 2 and Fig. 4 using the same optical transmission setup as in Fig. 3a, replacing the PAM4 drive with a 0.5 to 40 GHz periodic Gaussian noise probe. We played the quantized probe on the 93.4-GSa/s arbitrary waveform generator (AWG), recorded the photodetected waveforms at −2 dBm ROP with the 200-GSa/s real-time oscilloscope (RTO) after 5 km of SMF, and referenced each state to the 0-km back-to-back response of state S0. We estimated the complex transfer functions via Welch processing and took the pointwise median of dip-constrained full-band fits across repeated runs, as detailed in Supplementary Note 2 and Supplementary Fig. 2. For states S0 to S4 in Fig. 2l, we inverted the dynamic effective chirp parameter $\alpha$ from the unrounded median fitted null frequencies $f_0$ via $\alpha = \cot(\pi D L \lambda^2 f_0 / c)$, adopting D = 17 $ps \cdot nm^{-1} \cdot km^{-1}$, L = 5 km, and $\lambda$ = 1549.5 nm.

### High-speed PAM4 transmission and offline DSP

For the link in Fig. 3a, we amplified 1549.5-nm continuous-wave light from a tunable laser (Coherent Solutions MTP1000 with LaserBlade) using an erbium-doped fiber amplifier (Amonics AEDFA-27-B-FA) and aligned its polarization with a manual three-paddle controller. After 5 km of G.652.D SMF (YOFC), we detected the signal with a 40-GHz photodetector (OVLINK PD-1000). We generated 8-bit drive waveforms at 93.4 GSa/s using an AWG (Keysight M8196A, 32-GHz analog bandwidth), boosted them with an RF driver (Centellax OA4SMM4), and coupled them via a 67-GHz ground-signal-ground probe (Ceyear 36102LC-150-1000). We digitized the detected signal at 200 GSa/s on an 80-GHz, 8-bit RTO (Longsight ExWave TS080 series).

We built Gray-mapped PAM4 frames with 1,023 PRBS10 training symbols and 65,534 PRBS15 payload symbols, applied root-raised-cosine (RRC) shaping (0.20 roll-off, 16-symbol span, 4 samples per symbol), and resampled the periodic sequence to 93.4 GSa/s with 8-bit quantization. At the receiver, we corrected clock offsets within ±200 ppm, resampled to 4 samples per symbol, and applied matched RRC filtering. After timing and frame synchronization by minimizing training validation error, we equalized the symbol-rate stream using a 21-tap, T-spaced linear feed-forward equalizer trained over 971 training symbols via regularized least squares with fixed payload taps and decision thresholds. Over 65,524 payload symbols (131,048 bits), we evaluated pre-FEC BER and computed effective SNR in Fig. 3d and Fig. 4f to 4m as $SNR_{eff} = -20\log_{10}(EVM_{rms})$ from the root-mean-square error vector magnitude $EVM_{rms}$. For Fig. 3b, we estimated pre-equalization spectra over 32,768 payload symbols via a 4,096-point Hann-windowed Welch estimator (50% overlap, 100-MHz bins) referenced to the 2 to 5 GHz mean of S0, applying narrowband interpolation and 0.30-GHz Gaussian smoothing for display.

## Data availability

The data that support the findings of this study are available from the corresponding authors upon request.

## Code availability

The codes that support the findings of this study are available from the corresponding authors upon request.

## Acknowledgements

The authors thank Wuhan ANPI Optoelectronics Company Ltd. for the chip fabrication.

## Author contributions

S.Y., C.Z., J.X. and M.T. conceived and planned the research. M.D., S.L. and Y.L. designed and fabricated the devices. M.D. and S.L. performed the modulation and non-volatile characterization of the chips. X.Y. and X.H. conducted the high-speed optical communication experiments and offline digital signal processing. X.Y., M.D. and S.L. wrote the paper. S.C., M.Z., Z.Z., Y.Z., K.C. and H.Z. reviewed the manuscript and provided valuable comments. The work was supervised by S.Y., C.Z.,

J.X. and M.T.

## Competing interests

The authors declare no competing interests.

## Funding

This work was supported by the National Key Research and Development Program of China (No. 2025YFA1212900), the National Natural Science Foundation of China (Nos. 62205119, 62635007 and 62675101), the Hubei Province Technological Innovation Program Project (No. 2025BAA003), the Fundamental Research Funds for the Central Universities, and the Hubei Optical Fundamental Research Centre.